\documentclass[a4paper,fleqn]{cas-sc}

\def\tsc#1{\csdef{#1}{\textsc{\lowercase{#1}}\xspace}}
\tsc{WGM}
\tsc{QE}
\begin{document}
\let\WriteBookmarks\relax
\def\floatpagepagefraction{1}
\def\textpagefraction{.001}

\shorttitle{}    

\shortauthors{}  

\title [mode = title]{Geometry, resonance selection and critical scaling in oval billiards}  



%       orcid=0009-0007-1770-4599,

\author[1]{Mayla A. M. de Almeida\corref{cor1}}[orcid=0009-0007-1770-4599] %[<options>]

\cormark[1]


\ead{mayla.almeida@unesp.br}



\affiliation[1]{organization={Department of Physics, São Paulo State University (UNESP)},
            addressline={Av. 24A, 1515},
            city={Rio Claro},
            postcode={13506-900},
            state={São Paulo},
            country={Brazil}}

\author[1]{Edson Denis Leonel}%[]

% Footnote of the second author

% Email id of the second author
%\ead{}


\credit{}

\cortext[1]{Corresponding author}

\fntext[1]{}


\begin{abstract}
We study circular billiards deformed by a single angular harmonic, $R(\theta)=1+\epsilon\cos(p\theta)$, for $p=1,2,3,4$. A first-order expansion of unperturbed periodic-polygon lengths shows that a primitive-period-$q$ resonance couples to the deformation only when $q$ divides $p$. Thus, the diameter resonance is selected at first order for even $p$, while its contribution cancels for odd $p$. For $p=1$, the deformation is equivalent to a translation at first order and develops an effective quadrupolar component at second order. Exact linear-stability analysis shows that the horizontal period-two orbit is elliptic for $0<\epsilon<\sqrt{2}-1$. Numerical phase portraits at equal fractions of the convexity threshold illustrate differences in island distributions. We compare the published saturation exponent for $p=2$ with the estimate $0.500(7)$ for $p=4$; assuming independent, comparable uncertainties, they are compatible. This comparison separates geometric resonance selection from the scaling of a measure of chaotic-layer fluctuations and clarifies the limits of extending that scaling to other harmonics.
%The deformation of a circular billiard by a single angular harmonic provides a natural setting for investigating the interplay between boundary geometry and the organization of resonant motion. We consider the family $R(\theta)=1+\epsilon\cos(p\theta)$, focusing on $p=1,2,3,4$. A first-order expansion of the length of unperturbed periodic polygons shows that a resonance of primitive period $q$ couples directly to the deformation only when $q$ divides $p$. Consequently, the diameter resonance is selected at first order for even $p$, whereas its first-order contribution cancels for odd $p$. The case $p=1$ is particularly instructive: the deformation is equivalent to a translation of the circle at first order and acquires an effective quadrupolar component at second order. An exact linear stability calculation confirms that the horizontal period-two orbit for $p=1$ is elliptic for $0<\epsilon<\sqrt{2}-1$. Numerical phase portraits at equal fractions of the convexity threshold illustrate the resulting differences in the distribution of islands. We also compare the previously published saturation exponent for $p=2$ with the reported estimate $0.500(7)$ for $p=4$, which is compatible with the former if the quoted uncertainties are independent and comparable. The comparison distinguishes the geometric selection of resonances from the scaling of a particular measure of chaotic-layer fluctuations and identifies the limits of extending the latter to other harmonics.

%Here goes the abstract \nocite{*}%% Remove this line from your manuscript.
\end{abstract}


\begin{highlights}
\item Resonance $q$ couples at first order only when $q$ divides harmonic $p$
\item Diameter resonance is selected for even $p$ and cancels at first order for odd $p$
\item The $p = 4$ saturation exponent agrees with $p=2$ within reported uncertainties
\end{highlights}

% Keywords
\begin{keywords}
Oval billiards \sep Hamiltonian dynamics \sep Resonance selection \sep Chaotic diffusion \sep Critical scaling
\end{keywords}

\maketitle

% Main text

\section{Introduction}
Billiards establish a direct connection between geometry and Hamiltonian dynamics: in the absence of forces between successive collisions, the boundary alone determines whether periodic, quasiperiodic and chaotic trajectories coexist. In particular, perturbations of a circular billiard provide a geometrically transparent realization of the breakup of resonant invariant curves and the formation of chains of islands \cite{ref1,ref2,ref3}. Despite the simplicity of the reflection law, the relative arrangement of these structures can be markedly different for different boundary harmonics. The geometry of oval and elliptical-oval billiards has motivated several numerical and analytical investigations \cite{ref4}.

Recent studies of the transition from integrability to chaos in the oval billiard $R(\theta)=1+\epsilon\cos(2\theta)$ have characterized a measure of fluctuations within the chaotic layer, its continuous disappearance as the deformation tends to zero, and its divergent response function \cite{ref5,ref6}. Those studies addressed symmetry breaking, confined diffusion and the role of islands in transport. A different question, addressed here, concerns the role of the angular harmonic itself: which resonances are selected by the geometry, and to what extent can the fluctuation scaling established for $p=2$ be extended to a different harmonic?

There is a useful distinction between the formation of resonant structures and the onset of chaotic transport. A chain of elliptic islands may occupy a substantial region of phase space even when its surrounding stochastic layer is very thin. The measure of fluctuations within that layer need not scale in the same manner as the width of the full resonance. This distinction is relevant to statistical descriptions of deterministic transport, in which the accessible component, its confinement and the fluctuations within it determine the observed saturation. Moreover, the deformation at which the boundary loses positive curvature depends strongly on the harmonic index. A comparison at equal absolute deformation can therefore place different billiards at markedly different distances from this geometric threshold.

The breakup and persistence of resonant caustics under perturbations of circular billiards have been studied using discrete variational and Melnikov methods \cite{ref7,ref8}. We use the elementary polygon-length formulation of this selection mechanism to interpret phase portraits of the single-harmonic family. Our contribution relative to Refs. \cite{ref5,ref6} is the harmonic-resolved comparison, including the special role of translations at $p=1$, a parity criterion for the diameter resonance, and a comparison of the reported fluctuation scaling for $p=2$ and $p=4$. The selection rule itself is an application of established perturbation theory, not a claim of a new general theorem.

This paper is organized as follows. Section \ref{sec:model} introduces the collision map, its numerical implementation and a geometric normalization of the deformation. Section \ref{sec:res} derives the first-order resonance selection rule and examines the exceptional first harmonic, including the stability of its horizontal period-two orbit. In Section \ref{sec:phase}, we compare phase-space portraits for different harmonics. Section \ref{sec:scaling} connects the geometry of selected chaotic components to the saturation of fluctuations and discusses the scaling estimate for $p=4$ in relation to the previously published result for $p=2$. Our conclusions are presented in Section \ref{sec:conclusion}.

\section{Collision dynamics and geometric control parameter}
\label{sec:model}
We consider a particle with constant speed confined by the static boundary
\begin{equation}
R(\theta)=1+\epsilon\cos(p\theta),\quad p\in\mathbb{N},\quad 0\leq\epsilon<1.
\label{eq:boundary}
\end{equation}
The boundary point is $\mathbf r(\theta)=R(\theta)(\cos\theta,\sin\theta)$. The collision coordinates are the polar angle $\theta_n$ and the angle $\alpha_n\in(0,\pi)$ between the positively oriented tangent and the outgoing velocity. Writing $\mathbf t=\mathbf r'/|\mathbf r'|$ and $\mathbf n=(-t_y,t_x)$ for the inward normal, the unit outgoing direction is
\begin{equation}
 \mathbf d_n=\cos\alpha_n\,\mathbf t_n+\sin\alpha_n\,\mathbf n_n.
\end{equation}
To determine the next collision, consider the straight trajectory $\mathbf r(\theta_n)+\lambda\mathbf d_n$, where $\lambda>0$ is the distance traveled from the current collision (the speed is constant). With $X(\theta)=R(\theta)\cos\theta$, $Y(\theta)=R(\theta)\sin\theta$, and $\mathbf d_n=(d_{x,n},d_{y,n})$, the condition that the next boundary point lies on this line is
\begin{equation}
 F(\theta)=d_{x,n}[Y(\theta)-Y(\theta_n)]
          -d_{y,n}[X(\theta)-X(\theta_n)]=0.
 \label{eq:collision}
\end{equation}
All quantities except $\theta$ are known at collision $n$. Equation~(\ref{eq:collision}) is simply the vanishing of the planar cross product between the direction of motion and the displacement to a candidate boundary point. In contrast to an equation written using the slope of the trajectory, it remains well defined for vertical as well as horizontal flights.

The starting point $\theta=\theta_n$ is a trivial root and must be discarded. In a strictly convex table, a line entering the interior intersects the boundary at exactly one further point. It is convenient to write $\theta=\theta_n+u$, with $0<u<2\pi$. Immediately after $u=0$ the function $F$ is negative, because $\mathbf d_n\times\mathbf r'(\theta_n)=-|\mathbf r'(\theta_n)|\sin\alpha_n<0$; immediately before $u=2\pi$ it is positive. The nontrivial root can therefore be found by bisection using these one-sided signs. Starting with the interval $(0,2\pi)$, evaluate $F$ at its midpoint and retain the half interval containing the sign change. Repeating this step until the desired angular tolerance is reached gives $u_*$ and hence $\theta_{n+1}=(\theta_n+u_*)\bmod 2\pi$. The root is checked by requiring $\lambda=[\mathbf r(\theta_{n+1})-\mathbf r(\theta_n)]\cdot\mathbf d_n>0$. The procedure applies in the strictly convex regime used for the comparative portraits; a nonconvex table would require selecting the nearest forward intersection among potentially several roots.

At the new collision point the tangential component of the velocity remains unchanged, while the normal component reverses sign. In vector notation the outgoing direction becomes $\mathbf d_{n+1}=\mathbf d_n-2(\mathbf d_n\cdot\mathbf n_{n+1})\mathbf n_{n+1}$. The new angle is obtained from $\alpha_{n+1}=\operatorname{atan2}(\mathbf d_{n+1}\cdot\mathbf n_{n+1},\mathbf d_{n+1}\cdot\mathbf t_{n+1})$, taking values in $(0,\pi)$. Repetition of these operations generates the collision sequence $(\theta_n,\alpha_n)$.

In the circular limit, the map becomes
\begin{equation}
 \theta_{n+1}=\theta_n+2\alpha_n\pmod{2\pi},\qquad
 \alpha_{n+1}=\alpha_n.
 \label{eq:circle}
\end{equation}
The collision map preserves the billiard measure $\sin\alpha\,ds\,d\alpha$, where $s$ is arclength \cite{ref1,ref2}; in polar coordinates $ds=\sqrt{R^2+R'^2}\,d\theta$. Thus the plots in $(\theta,\alpha)$ are not in constant-density canonical coordinates.

A second important parameter is the curvature. In polar coordinates it is
\begin{equation}
 \kappa=\frac{R^2+2R'^2-RR''}{(R^2+R'^2)^{3/2}}.
\end{equation}
Writing $c=\cos(p\theta)$, the numerator is
\begin{equation}
 1+(2+p^2)\epsilon c+\epsilon^2[2p^2+(1-p^2)c^2].
\end{equation}
For $p\geq1$ the minimum on $-1\leq c\leq1$ occurs at $c=-1$, giving $(1-\epsilon)[1-(1+p^2)\epsilon]$. Hence the first zero of curvature occurs at
\begin{equation}
 \epsilon_c(p)=\frac{1}{1+p^2}.
 \label{eq:epsc}
\end{equation}
This geometric threshold is distinct from the integrable limit $\epsilon=0$. Strictly positive curvature allows the application of the near-boundary caustic theorem for sufficiently smooth convex tables \cite{ref9}. To compare different harmonics at a common relative deformation, we introduce
\begin{equation}
 \eta=(1+p^2)\epsilon=\epsilon/\epsilon_c(p).
 \label{eq:eta}
\end{equation}
The range $0\leq\eta<1$ ensures strict convexity, not identical chaotic fractions or identical perturbation strengths in every resonance. The distinction is important because the curvature and the resonant coupling are controlled by different combinations of parameters.

\section{Selection of resonances by the boundary harmonic}
\label{sec:res}
For the circle, Eq.~(\ref{eq:circle}) implies that a trajectory returns to its initial boundary point after $q$ collisions when $2q\alpha=2\pi m$. Here $q\geq2$ is the primitive period (the smallest number of collisions needed for a return) and $m$ is the number of turns in the lifted angular coordinate, with $1\leq m<q$ and $\gcd(m,q)=1$. The vertices of this regular or star polygon are $\theta_j=\theta_0+2\pi mj/q$, $j=0,\ldots,q-1$, with $\theta_q\equiv\theta_0\pmod{2\pi}$. The parameter $\theta_0$ fixes its orientation. Rotating the polygon does not change its length in a circular table.

Periodic billiard trajectories satisfy a variational principle: the sum of chord lengths is stationary with respect to displacements of the vertices along the boundary, a condition equivalent to specular reflection \cite{ref2,ref7}. The boundary deformation changes the radial distances at the vertices and hence the polygon length. To see this explicitly, the cosine law gives $\ell_j^2=R_j^2+R_{j+1}^2-2R_jR_{j+1}\cos(2\pi m/q)$, with $R_j=1+\epsilon\cos(p\theta_j)$. Expanding the square root to first order yields
\begin{equation}
 \ell_j=2\sin(\pi m/q)+\epsilon\sin(\pi m/q)
 [\cos(p\theta_j)+\cos(p\theta_{j+1})]+O(\epsilon^2).
\end{equation}
Although the actual periodic orbit can shift its vertices when $\epsilon$ changes, these shifts do not contribute to the first variation of the total length, because the unperturbed polygon is already stationary. Each vertex enters two chords. Thus summing the expression above gives the first-order reduced length as a function of the original orientation,
\begin{equation}
 \mathcal L_q(\theta_0;\epsilon)=2q\sin(\pi m/q)
 +2\epsilon\sin(\pi m/q)\sum_{j=0}^{q-1}\cos\left(p\theta_0+\frac{2\pi pmj}{q}\right)+O(\epsilon^2).
 \label{eq:length}
\end{equation}
The sum has a direct geometric meaning: it adds the radial perturbations sampled by successive vertices. If $q$ divides $p$, every vertex samples the same phase of the boundary harmonic and the contributions add coherently. Otherwise the phases form a complete set of equally spaced points on the unit circle, possibly repeated, and their cosine sum vanishes. Equivalently, one may take the real part of the geometric series with ratio $z=\exp(2\pi i pm/q)$: for $z\ne1$ its sum is $(1-z^q)/(1-z)=0$, while for $z=1$ it is $q$. The condition $z=1$ is equivalent to $q\mid p$ because $m$ and $q$ are coprime. Writing $\mathcal L_q=\mathcal L_q^{(0)}+\epsilon\mathcal L_q^{(1)}+O(\epsilon^2)$, the result is
\begin{equation}
 \mathcal L_q^{(1)}(\theta_0)=\begin{cases}
 2q\sin(\pi m/q)\cos(p\theta_0), & q\mid p,\\
 0,&q\nmid p.
 \end{cases}
 \label{eq:rule}
\end{equation}
Here $\mathcal L_q^{(0)}=2q\sin(\pi m/q)$ is the length in the circle, and $\mathcal L_q^{(1)}$ measures its first-order sensitivity to the deformation at orientation $\theta_0$. The notation $q\mid p$ means that $p$ is an integer multiple of $q$. The distinction is between an orientation-dependent correction and a vanishing correction, not between the existence and absence of periodic orbits. In the former case, stationarity with respect to $\theta_0$ requires $\sin(p\theta_0)=0$, thereby selecting special orientations from the continuous family of circular polygons. In the latter case the first-order calculation cannot distinguish orientations; the degeneracy may be lifted at second or higher order \cite{ref8}. Neither the stability of every selected orbit nor the extent of its surrounding chaotic layer follows from this calculation alone. For example, a triangle ($q=3$) samples three distinct phases of the first harmonic, which cancel, but samples identical phases of the third harmonic, which add.

\begin{table}[b]
\caption{Geometric convexity thresholds and first-order selected circular resonances for the harmonics considered here. The listed angles are circular-limit locations, not fitted island centers. The entry for $p=1$ does not exclude finite-deformation islands (see the discussion below).}
\label{tab:res}
\centering
\begin{tabular}{cccc}
\hline
$p$ & $\epsilon_c$ & Directly selected $q$ & $\alpha/\pi$\\
\hline
1 & $1/2$ & none at first order & ---\\
2 & $1/5$ & 2 & $1/2$\\
3 & $1/10$ & 3 & $1/3,\,2/3$\\
4 & $1/17$ & 2, 4 & $1/4,\,1/2,\,3/4$\\
\hline
\end{tabular}

\end{table}
The simplest parity effect follows from the diameter family ($q=2$): the contributions at opposite points add for even $p$ and cancel for odd $p$. The selected angles can also be written as $\alpha=k\pi/p$, $k=1,\ldots,p-1$, after reduction of the fraction $k/p$. Table \ref{tab:res} summarizes these predictions. They are not a count of all islands: secondary resonances, higher-order effects and overlap of resonant domains are not captured by the leading-order calculation.

\subsection{The exceptional first harmonic: translation and effective deformation}
\label{sec:first}
The case $p=1$ illustrates why a cancellation at first order does not imply an integrable billiard at finite $\epsilon$. It is helpful to distinguish a change of position from a change of shape. Translating a circular table in the plane does not change the billiard dynamics: all chord lengths, incidence angles and reflection laws are unchanged. However, if the displaced circle is described using the original polar origin, its radius is no longer constant.

Consider a unit circle whose center has moved from $(0,0)$ to $(\epsilon,0)$. Its Cartesian equation is $(x-\epsilon)^2+y^2=1$. Substituting $x=r\cos\theta$ and $y=r\sin\theta$ gives a quadratic equation for $r$. The positive root is
\begin{equation}
 R_{\rm tr}(\theta)=\epsilon\cos\theta+\sqrt{1-\epsilon^2\sin^2\theta}
 =1+\epsilon\cos\theta-\tfrac12\epsilon^2\sin^2\theta+O(\epsilon^4).
\end{equation}
Thus the first harmonic in Eq.~(\ref{eq:boundary}) represents a translation at linear order in $\epsilon$, but not an exact translation: the quadratic correction in the displaced-circle radius is absent from the actual boundary. This is the geometric reason why a linear calculation cannot detect a preferred orientation of a periodic polygon for $p=1$.

To expose the residual shape change, introduce a new coordinate origin at $C=(\epsilon,0)$, without modifying the physical table. Denote the position vector relative to $C$ by $\mathbf r_C=\mathbf r-C$, its polar angle by $\varphi$, and its magnitude by $\rho$. Substitution of $R=1+\epsilon\cos\theta$ gives the exact identity
\begin{align}
 \rho^2&=R^2-2\epsilon R\cos\theta+\epsilon^2\nonumber\\
 &= (1+\epsilon\cos\theta)^2-2\epsilon(1+\epsilon\cos\theta)\cos\theta+\epsilon^2\nonumber\\
 &=1+\epsilon^2\sin^2\theta.
 \label{eq:radiuscenter}
\end{align}
In particular, the horizontal endpoints are $(1+\epsilon,0)$ and $(-1+\epsilon,0)$, both a unit distance from $C$. At $\theta=\pi/2$ and $3\pi/2$, the distance from $C$ is $\sqrt{1+\epsilon^2}$. The difference between these radial distances is of order $\epsilon^2$, so no residual deformation of order $\epsilon$ is present. The point $C$ is a convenient origin for the expansion, not a claim that the table has exact central symmetry.

The two polar angles are related by $\varphi=\operatorname{atan2}(R\sin\theta,R\cos\theta-\epsilon)$. In the weak-deformation limit $\varphi=\theta+\epsilon\sin\theta+O(\epsilon^2)$. Since the angular dependence of Eq.~(\ref{eq:radiuscenter}) is already multiplied by $\epsilon^2$, replacing $\theta$ by $\varphi$ changes the expansion only at order $\epsilon^3$. Taking the square root and using $\sin^2\varphi=(1-\cos2\varphi)/2$, we obtain
\begin{equation}
 \rho(\varphi)=1+\frac{\epsilon^2}{4}-\frac{\epsilon^2}{4}\cos(2\varphi)+O(\epsilon^3).
 \label{eq:translate}
\end{equation}
The constant correction $\epsilon^2/4$ represents a uniform change in the reference radius. Such a rescaling changes lengths but not the angular collision dynamics. The term proportional to $\cos(2\varphi)$ is the leading shape deformation. It is called quadrupolar because it is the second angular Fourier harmonic: its sign alternates between the horizontal and vertical directions, with two maxima and two minima over a full rotation. The terminology refers only to the angular geometry, not to an external quadrupole force. The Fourier description of boundary perturbations and its relevance to resonant caustics are discussed in Refs.~\cite{ref7,ref8}.

The minus sign in Eq.~(\ref{eq:translate}) indicates a leading elongation along the vertical direction. To this order the shape agrees with an ellipse of horizontal and vertical semiaxes $a=1$ and $b=1+\epsilon^2/2$: its polar radius is $[\cos^2\varphi/a^2+\sin^2\varphi/b^2]^{-1/2}=1+(\epsilon^2/2)\sin^2\varphi+O(\epsilon^4)$. The analogy is useful because in an elliptical billiard the short-axis period-two orbit is elliptic and the long-axis orbit is hyperbolic \cite{ref2,ref10}. An ellipse is nevertheless integrable. The analogy therefore explains the organization of resonant motion but cannot establish chaos or determine the thickness of the stochastic layer. Higher-order terms distinguish the actual table from this approximate ellipse.

\subsection{An exact stability check for the first harmonic}
The appearance of a central island for $p=1$ can be explained more directly, without relying exclusively on the expansion above. The horizontal chord between $\theta=0$ and $\theta=\pi$ is an exact period-two orbit because the tangents at both endpoints are vertical. Both collisions occur at $\alpha=\pi/2$, and the flight length is $L=2$ independently of $\epsilon$. The curvatures at the two endpoints, obtained from the curvature formula in Section~\ref{sec:model}, are
\begin{equation}
 \kappa_+=\frac{1+2\epsilon}{(1+\epsilon)^2},\qquad
 \kappa_-=\frac{1-2\epsilon}{(1-\epsilon)^2}.
\end{equation}
For a normal-incidence period-two orbit, the linearized round-trip map has unit determinant and trace $\operatorname{tr}J_2=4(1-L\kappa_+)(1-L\kappa_-)-2$ \cite{ref2}. This follows by composing two linear free-flight matrices $\left(\begin{smallmatrix}1&L\\0&1\end{smallmatrix}\right)$ with the reflection matrices $\left(\begin{smallmatrix}1&0\\-2\kappa_\pm&1\end{smallmatrix}\right)$ acting on a transverse displacement and a small angular deviation. Substituting $L=2$ and the curvatures gives
\begin{equation}
 \operatorname{tr}J_2=2-\frac{16\epsilon^2}{(1-\epsilon^2)^2}.
 \label{eq:tracep1}
\end{equation}
In the circular limit the trace is $2$, consistent with the marginal family of diameters. The orbit is linearly elliptic when $|\operatorname{tr}J_2|<2$, namely for $0<\epsilon<\sqrt{2}-1$. In particular, at the deformation $\epsilon=0.175$ used for $p=1$ in the equal-$\eta$ comparison, the trace is approximately $1.48$. The orbit at $(0,\pi/2)$ and $(\pi,\pi/2)$ is thus linearly elliptic, consistent with the central island chain in the phase portrait. The two locations are the two collision points of the same period-two orbit, and not two independent resonances. Linear ellipticity alone does not prove nonlinear stability at every parameter value. However, this exact calculation explains why the first-order entry in Table~\ref{tab:res} is entirely consistent with the observed islands at finite deformation.

For $p=2$ or $4$ the diameter resonance is selected already at order $\epsilon$; for $p=1$ its leading geometric splitting is quadratic. This distinction suggests comparing the widths of individual resonances using the effective shape perturbation, rather than assuming that the original radial amplitude has the same dynamical meaning for all $p$. It does not supply a critical exponent for chaotic fluctuations, which require a separate measurement.

\section{Comparison of phase-space structures}
\label{sec:phase}
\begin{figure}[!htbp] [h!]
\centering\includegraphics[width=0.93\linewidth]{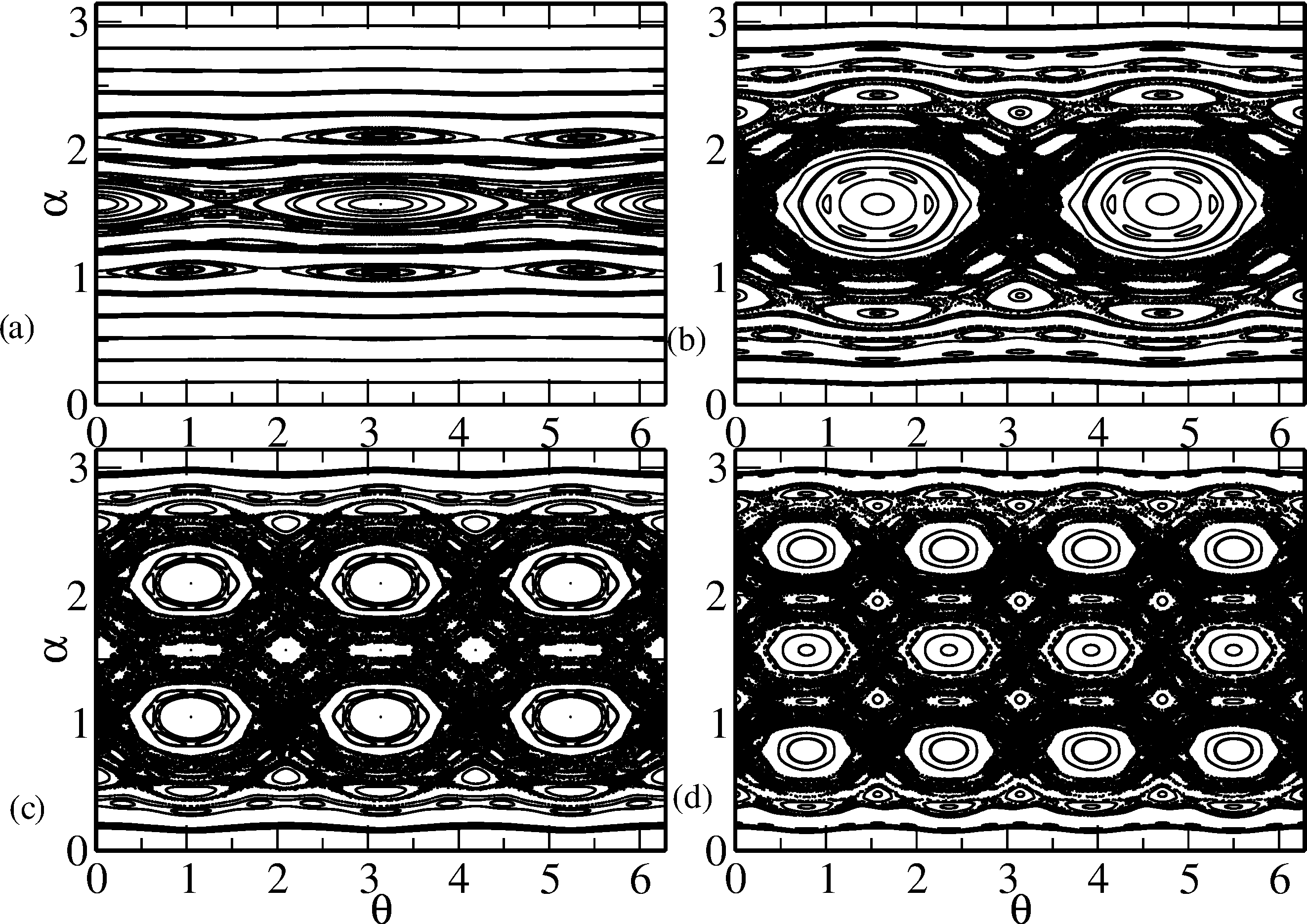}
\caption{Phase-space portraits for (a) $p=1$, (b) $p=2$, (c) $p=3$ and (d) $p=4$ at the same normalized deformation $\eta=0.35$. The corresponding values of $\epsilon$ are $0.175$, $0.070$, $0.035$ and $0.35/17$, respectively.}
 \label{fig:phase}
\end{figure}
Figure~\ref{fig:phase} compares the four harmonics at $\eta=0.35$. In all four panels, the phase portraits exhibit a mixed structure consisting of regular stability islands embedded in a chaotic layer and confined near $\alpha=0$ and $\alpha=\pi$ by intact whispering-gallery invariant spanning curves, consistent with the strictly convex regime ($\eta < 1$). The horizontal arrangement of the island chains directly reflects the $p$-fold angular periodicity of the boundary $R(\theta)=1+\epsilon\cos(p\theta)$. Notably, while $p=1$ displays a predominantly regular phase space with only a thin separatrix-like stochastic layer around the central chain, consistent with its leading quadratic effective deformation, the higher harmonics ($p=2, 3, 4$) develop substantially broader chaotic seas interconnecting the primary resonant structures.  
% MAYLA - DESCREVER A FIGURA.

For $p=1$ the central chain near $\alpha=\pi/2$ is consistent with the exact elliptic period-two orbit derived in Section~\ref{sec:res}. For $p=2$, the dominant first-order resonant level is likewise $\pi/2$, but its origin is a direct coupling to the second boundary harmonic. When $p=3$, the leading levels shift to $\alpha=\pi/3$ and $2\pi/3$, associated with the two orientations of circulation of period-three trajectories. For $p=4$, the central period-two resonance coexists with period-four structures near $\pi/4$ and $3\pi/4$. The predicted angles refer to the circular limit, so the centers and widths of the finite-deformation islands need not coincide precisely with those levels. The portraits illustrate a hierarchy of structures, not a proof that all scattered points are chaotic. Nor do they determine the chaotic fraction, which would require a quantitative phase-space classification using the invariant measure.

\begin{figure}[!htbp] [h!]
 \centering
 \begin{minipage}[t]{0.42\textwidth}\centering
 \includegraphics[width=\linewidth]{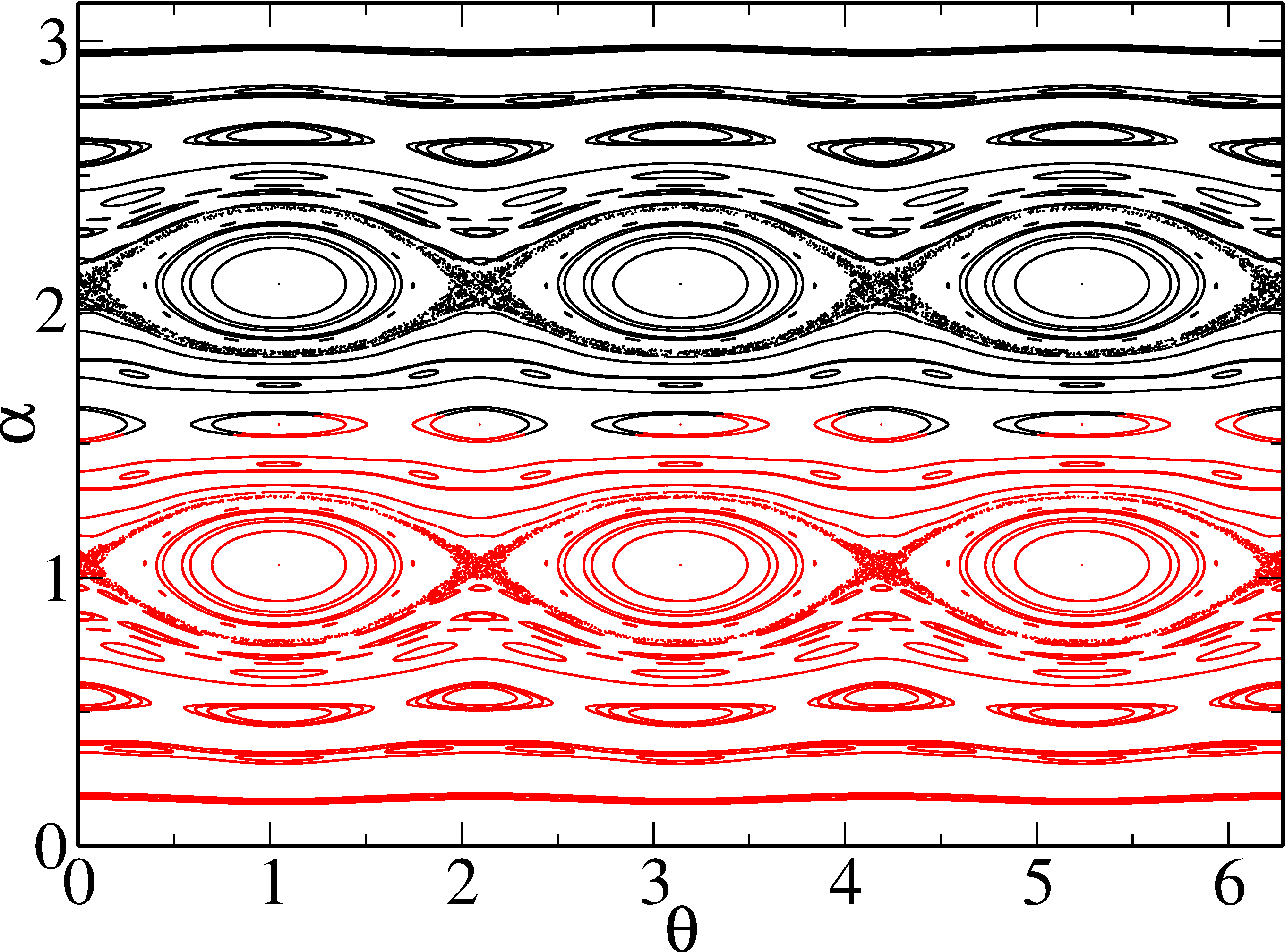}\\
 {\small (a) $p=3$}
 \end{minipage}\hfill
 \begin{minipage}[t]{0.42\textwidth}\centering
 \includegraphics[width=\linewidth]{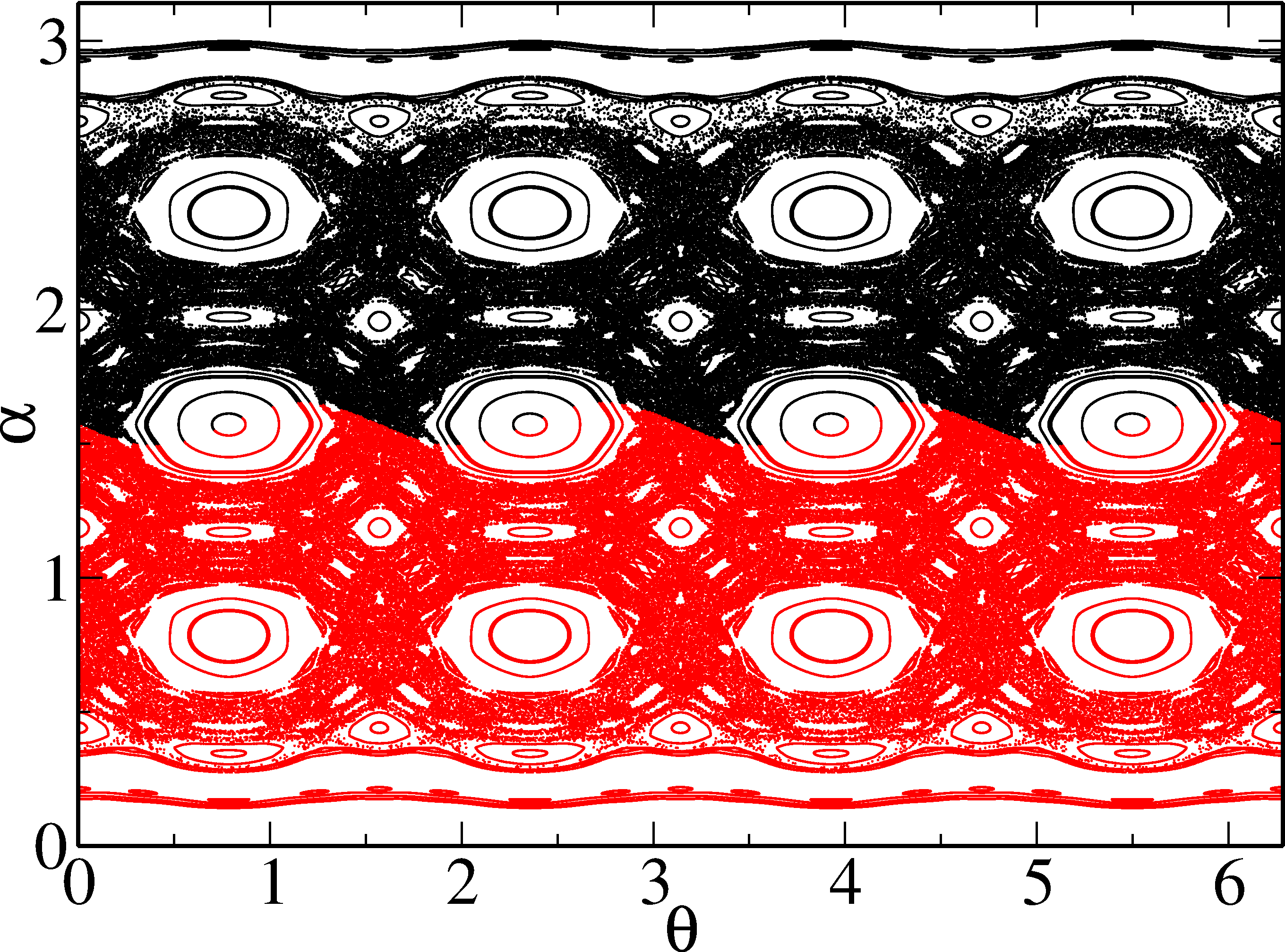}\\
 {\small (b) $p=4$}
 \end{minipage}
 \caption{Phase-space portraits for $\epsilon=0.02$: (a) $p=3$ and (b) $p=4$. The relative deformations are $\eta=0.20$ and $0.34$, respectively. The different number and position of the main island chains are consistent with the resonance selection rule. The two colors distinguish opposite signs of the angular momentum about the original polar origin.}
 \label{fig:archive}
\end{figure}
The earlier numerical portraits at fixed absolute deformation $\epsilon=0.02$, shown in Fig.~\ref{fig:archive}, illustrate the same distinction between $p=3$ and $p=4$. The two comparisons are complementary: fixed $\epsilon$ controls the radial amplitude, whereas fixed $\eta$ accounts for the different convexity thresholds. In either comparison the central region is not necessarily the natural location of the leading resonance. The geometry thus identifies the regions of phase space where a study of transport should be concentrated.

This observation is crucial when moving from phase portraits to a statistical characterization of the dynamics. A global variance of the reflection angle could mix distinct resonant components and regular trajectories; its dependence on the deformation would then reflect changes in the population of these components as well as fluctuations within them. We therefore restrict the next analysis to a selected chaotic layer and separate its internal dispersion from the displacement of its center and the overall size of its enclosing resonance.

\section{Scaling of fluctuations in a selected chaotic layer}
\label{sec:scaling}
The resonance analysis provides a geometrical criterion for choosing the component in which fluctuations are measured. Once a connected chaotic layer has been identified, the question is how its accessible width limits the spreading of a trajectory and how the resulting saturation changes as integrability is approached. Scaling studies of confined diffusion in area-preserving mappings and corrugated billiard-related systems provide the background for this approach \cite{ref11,ref12,ref13}. For the central chaotic stripe of the oval billiard with $p=2$, Refs.~\cite{ref5,ref6} introduced a measure of fluctuations relative to a numerically determined envelope. We retain that definition to compare the reported estimates for $p=2$ and $p=4$.

Let $\gamma=\alpha-\pi/2$. For a selected chaotic component, denote by $b(\theta)$ the numerically estimated lower envelope of $\gamma^2$. With $\omega=\gamma^2-b(\theta)$ the displacement is measured relative to the lower edge of the folded chaotic stripe. The envelope is a sampling-dependent estimate of the visited component. For an ensemble of $M$ trajectories the fluctuation measure of Refs. \cite{ref5,ref6} is
\begin{align}
 \Omega(n,\epsilon)&=\frac{1}{M}\sum_{i=1}^{M}
 \sqrt{\overline{\omega_i^2}-\overline{\omega_i}^{\,2}},\\
 \overline{\omega_i^k}&=\frac{1}{n}\sum_{j=1}^{n}\omega_{i,j}^k,\\
 W(n,\epsilon)&=\sqrt{\Omega(n,\epsilon)}.
 \label{eq:observable}
\end{align}
The overbar denotes a time average over $n$ collisions of trajectory $i$. The square root inside the ensemble sum is the temporal standard deviation of $\omega$ along that trajectory. The average over $M$ initial conditions produces $\Omega$, and the outer square root defines the angular-scale observable $W$. For sufficiently long observation times, confinement within a bounded component can yield a saturation value. Here $W_{\rm sat}=\omega_{\rm rms,sat}$ follows the notation of the previous studies. The outer square root is essential when comparing exponents: a scaling of $W_{\rm sat}\sim\epsilon^{\widetilde\alpha}$ corresponds to $\Omega_{\rm sat}\sim\epsilon^{2\widetilde\alpha}$. Neither quantity is identical to the full resonance width in $\alpha$ or to the chaotic area. In fact, if the sampled values of $\omega$ are contained in an interval of length $B$, their temporal standard deviation is at most $B/2$. Consequently, $W\leq\sqrt{B/2}$ for an ensemble confined to that interval. This bound illustrates how geometrical confinement restricts the saturation of fluctuations, without imposing a scaling exponent or a uniform probability distribution.

\begin{figure}[!ht] [h!]
\centering\includegraphics[width=0.46\columnwidth]{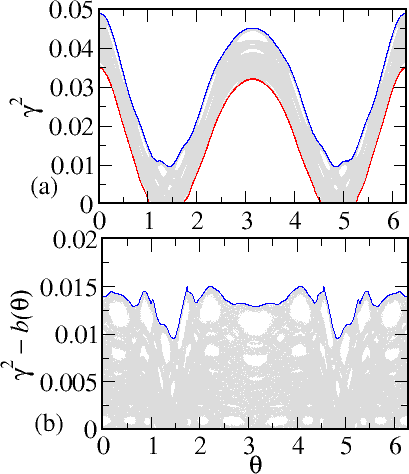}
\caption{Construction of the local fluctuation coordinate for $p=1$ and $\epsilon=0.2$. (a): folded component in the $(\theta,\gamma^2)$ plane, with estimated upper (blue) and lower (red) envelopes. (b): the same component after subtracting the lower envelope, $\omega=\gamma^2-b(\theta)$. The vertical scales differ between panels.}
 \label{fig:p1stripe}
\end{figure}
Figure~\ref{fig:p1stripe} illustrates the construction for $p=1$. Before the subtraction, the location of the folded stripe varies strongly with $\theta$. Subtracting the estimated lower envelope removes this geometrical baseline while retaining the variations in the local thickness of the sampled layer. It does not make the layer uniform, and the resulting distribution can still reflect islands, correlations and nonuniform sampling. The transformation is therefore a practical way to define a local fluctuation coordinate, rather than a canonical transformation or a direct measurement of the chaotic area. For $p=1$, the effective quadrupolar amplitude is of order $\epsilon^2$, but the thickness of the stochastic layer is not determined by this amplitude alone. For $p=3$, the leading resonances are off center, so folding around $\pi/2$ can combine distinct components unless the relevant chaotic layer is selected explicitly. These considerations motivate concentrating the quantitative comparison on $p=2$ and $p=4$, for which the diameter resonance is directly selected at first order.

\begin{figure}[!ht] [h!]
 \centering\includegraphics[width=0.85\linewidth]{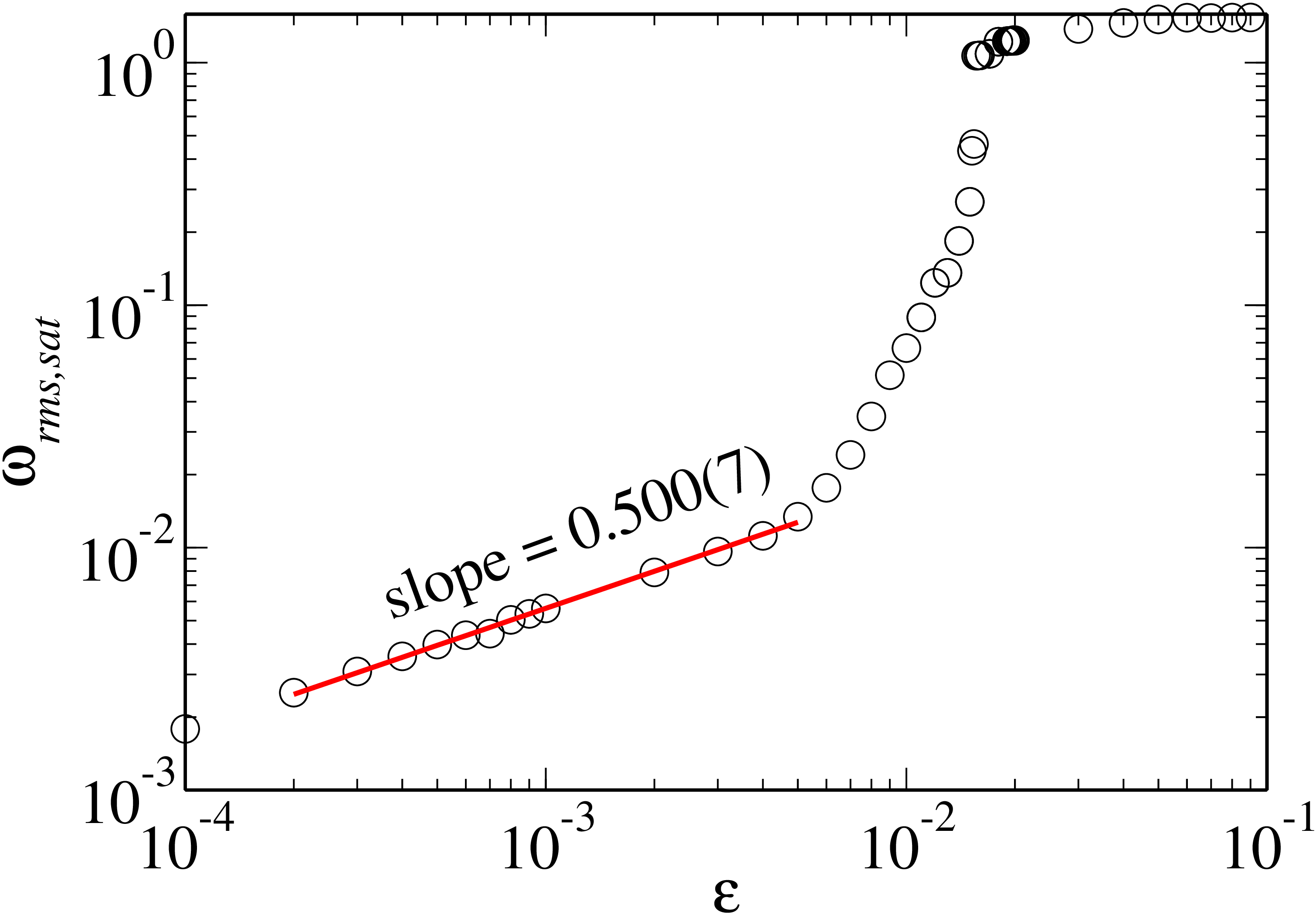}
 \caption{Reported saturation value $\omega_{\rm rms,sat}$ as a function of $\epsilon$ for $p=4$ (original numerical plot). The red line marks the original power-law fit over the low-deformation interval, yielding $\widetilde\alpha_4=0.500(7)$. The points outside this interval are retained to display the departure from the near-integrable scaling regime.}
 \label{fig:scaling}
\end{figure}
Figure~\ref{fig:scaling} presents the original numerical estimate of the saturation observable for $p=4$. The original simulation description reports an ensemble of $M=10^3$ initial conditions, with initial polar angles uniformly distributed in $[0,2\pi]$ and reflection angles chosen near the lower edge of the selected stripe. The fitted interval is distinct from the complete range of deformation shown in the figure. In the low-deformation range (approximately $2\times10^{-4}$ to $5\times10^{-3}$, as read from the plot), the data follow a nearly straight line in logarithmic coordinates. The original fit gives $\widetilde\alpha_4=0.500(7)$. The precise fitting endpoints, time window, numerical convergence and statistical meaning of the quoted uncertainty should be verified against the original simulation records. No new fit is claimed here.

At larger $\epsilon$, the points rise above the extrapolation of the fitted line, followed by a pronounced increase at deformations of order $10^{-2}$ and an apparent plateau at still larger deformation. These features are relevant because they delimit the region in which the low-deformation law is observed. They should not be interpreted as additional critical exponents. For $p=4$, $\epsilon_c=1/17\simeq0.0588$, whereas the strong upward departure begins well below this value. Consequently the departure cannot simply be identified with loss of convexity. A change in the accessible chaotic component, overlap with neighboring resonant structures or finite-time sampling could contribute; the archived saturation curve alone cannot distinguish these mechanisms. The plateau at large deformation is also not evidence for a separate transition. Retaining the entire original graph makes the restricted domain of validity of the reported fit explicit.

For comparison, the published result for $p=2$ is $\widetilde\alpha_2=0.507(2)$ \cite{ref5,ref6}. The central estimates differ by $0.007$. If the quoted uncertainties are independent and represent comparable one-standard-deviation errors, their combined uncertainty is $\sqrt{0.002^2+0.007^2}\simeq0.0073$. The difference would then be less than one combined standard deviation. The result for $p=4$ is therefore compatible with the previously reported scaling for $p=2$ under this assumption. This is a comparison of two even harmonics using the reported observable, not a determination of a universal exponent for every $p$. In particular, the square root in the definition of $W$ must be applied consistently in both simulations before such a conclusion can be strengthened.

For a power-law description $W_{\rm sat}=A_p\epsilon^{\widetilde\alpha_p}$, the associated response function is
\begin{equation}
 \chi_p=\frac{dW_{\rm sat}}{d\epsilon}
 =A_p\widetilde\alpha_p\epsilon^{\widetilde\alpha_p-1}.
\end{equation}
If the low-deformation scaling extends asymptotically to the integrable limit, the response would diverge in the limit $\epsilon\to0^+$ whenever $0<\widetilde\alpha_p<1$. Expressing the same relation in terms of $\eta$ only changes the amplitude at fixed $p$: $W_{\rm sat}=A_p(1+p^2)^{-\widetilde\alpha_p}\eta^{\widetilde\alpha_p}$. This elementary observation provides a practical framework for future comparisons of amplitudes and crossover ranges without confusing the loss of convexity with the onset of chaos.

\section{Conclusions}\label{sec:conclusion}
The single-harmonic deformation of the circular billiard selects its primary resonances through a simple divisibility condition on the harmonic index and the primitive polygon period. This gives a parity distinction for the diameter resonance and predicts the leading resonant levels observed in the comparative phase portraits. The first harmonic is geometrically exceptional because its first-order deformation can be removed by translating the origin; its leading centered deformation is quadrupolar and quadratic in the original control parameter. The exact round-trip stability calculation identifies the horizontal period-two orbit as elliptic over a finite interval of deformation, resolving the apparent absence of a first-order resonance for $p=1$. Comparing phase portraits at fixed $\epsilon/\epsilon_c$ makes it possible to separate, at least qualitatively, harmonic selection from proximity to the geometric loss of convexity.

The reported fluctuation exponent for $p=4$ is compatible with the previously published estimate for $p=2$ if their quoted uncertainties are independent and comparable. This provides a limited test of the previously proposed scaling scenario for a second even harmonic, not evidence for the same exponent in every geometry. The results suggest that geometry selects the location and hierarchy of resonances, while chaotic transport in each selected component requires its own quantitative characterization. A systematic determination of component-specific scaling for odd harmonics, together with convergence tests of the envelope, fitting intervals and observation times, is a natural continuation of this study.

\section*{Acknowledgments}
M.A.M.A. acknowledges support from CAPES. E.D.L. acknowledges support from the Brazilian agencies CNPq (Grants Nos. 301318/2019-0 and 304398/2023-3) and FAPESP (Grants Nos. 2019/14038-6 and 2021/09519-5). The authors acknowledge the computational resources of the Center for Scientific Computing of S\~ao Paulo State University (UNESP).

%\section{}\label{}


%\bibliographystyle{cas-model2-names}

%\bibliography{cas-refs}

\begin{thebibliography}{99}
\bibitem{ref1} N. Chernov and R. Markarian, \textit{Chaotic Billiards} (American Mathematical Society, Providence, 2006), doi:10.1090/surv/127.
\bibitem{ref2} S. Tabachnikov, \textit{Geometry and Billiards} (American Mathematical Society, Providence, 2005), doi:10.1090/stml/030.
\bibitem{ref3} M. V. Berry, Regularity and chaos in classical mechanics, illustrated by three deformations of a circular `billiard', Eur. J. Phys. \textbf{2}, 91--102 (1981), doi:10.1088/0143-0807/2/2/006.
\bibitem{ref4} D. F. M. Oliveira and E. D. Leonel, On the dynamical properties of an elliptical--oval billiard with static boundary, Commun. Nonlinear Sci. Numer. Simul. \textbf{15}, 1092--1102 (2010).
\bibitem{ref5} E. D. Leonel, M. A. M. de Almeida, J. P. Tarigo, A. C. Marti, and D. F. M. Oliveira, Describing a universal critical behavior in a transition from order to chaos, Phys. Rev. E \textbf{113}, 054220 (2026), doi:10.1103/7231-j7zv.
\bibitem{ref6} E. D. Leonel, M. A. M. de Almeida, J. P. Tarigo, A. C. Marti, and D. F. M. Oliveira, Universal second-order phase transition from integrability to chaos, EPL \textbf{155}, 20002 (2026), doi:10.1209/0295-5075/ae7469.
\bibitem{ref7} R. Ram\'{i}rez-Ros, Break-up of resonant invariant curves in billiards and dual billiards associated to perturbed circular tables, Physica D \textbf{214}, 78--87 (2006), doi:10.1016/j.physd.2005.12.007.
\bibitem{ref8} C. E. Koudjinan and R. Ram\'{i}rez-Ros, High-order persistence of resonant caustics in perturbed circular billiards, Ergodic Theory Dyn. Syst. \textbf{46}, 514--542 (2026), doi:10.1017/etds.2025.10248.
\bibitem{ref9} V. F. Lazutkin, The existence of caustics for a billiard problem in a convex domain, Math. USSR-Izv. \textbf{7}, 185--214 (1973), doi:10.1070/IM1973v007n01ABEH001932.
\bibitem{ref10} A. Akopyan, R. Schwartz, S. Tabachnikov, Billiards in ellipses revisited, European J. Math. \textbf{8}, 1313--1327 (2022), doi:10.1007/s40879-020-00426-9.
\bibitem{ref11} E. D. Leonel, P. V. E. McClintock, and J. K. L. da Silva, Fermi-Ulam accelerator model under scaling analysis, Phys. Rev. Lett. \textbf{93}, 014101 (2004), doi:10.1103/PhysRevLett.93.014101.
\bibitem{ref12} E. D. Leonel, Corrugated waveguide under scaling investigation, Phys. Rev. Lett. \textbf{98}, 114102 (2007), doi:10.1103/PhysRevLett.98.114102.
\bibitem{ref13} E. D. Leonel, \textit{Dynamical Phase Transitions in Chaotic Systems} (Springer, 2023), doi:10.1007/978-981-99-2244-4.
\end{thebibliography}



\end{document}